\documentclass[11pt]{article}

\usepackage{graphicx}
\usepackage{amsmath, amssymb}
\usepackage{booktabs}
\usepackage{caption}
\usepackage{subcaption}
\usepackage{setspace}
\usepackage{hyperref}
\usepackage{authblk}
\usepackage{siunitx}
\usepackage[left]{lineno}
\usepackage[margin=1in]{geometry}
\usepackage{tabularx}
\usepackage{array}
\usepackage{threeparttable}

\title{ICE-T: An Integrated Ice Crystal Embeddings and Thermodynamics Dataset}

\author[1]{Joseph Ko\thanks{Corresponding author: jk4730@columbia.edu}}
\author[3, 4]{Hariprasath Govindarajan}
\author[3]{Fredrik Lindsten}
\author[2]{Vanessa Przybylo}
\author[2]{Kara Sulia}
\author[1]{Marcus van Lier-Walqui}
\author[1]{Kara Lamb}

\affil[1]{Columbia University }
\affil[2]{University at Albany}
\affil[3]{Linköping University}
\affil[4]{Qualcomm Auto Ltd Sweden Filial}

\date{}  

\begin{document}

\maketitle

\section*{Abstract}
Cloud microphysical processes remain a major source of uncertainty within atmospheric models, particularly for ice-containing clouds. Although in situ microphysical measurements have been collected during numerous airborne field campaigns, datasets from different instruments and campaigns often remain fragmented, limiting systematic multi-campaign analyses. We present a harmonized, multi-campaign dataset that integrates ice crystal imagery from Cloud Particle Imagers (CPI) with co-located thermodynamic measurements. The dataset covers 15 airborne campaigns with thermodynamics measurements, 12 of which include Cloud Particle Imager (CPI) imagery (approximately 3.2 million images). Each image is joined with available co-located environmental and auxiliary measurements. In addition, we provide 384-dimensional and 64-dimensional embeddings of each CPI image learned using self-supervised learning. The final curated dataset contains approximately 1.8 million complete records from 11 CPI campaigns, each paired with five core thermodynamic variables: air temperature, static pressure, water vapor mixing ratio, supersaturation with respect to ice, and supersaturation with respect to liquid water. This synchronized dataset supports holistic investigations of ice microphysical processes across diverse atmospheric conditions and the development of data-driven, microphysical models.

\section{Background \& Summary}
Clouds remain one of the leading sources of uncertainty in atmospheric models, including weather and climate models \cite{morrison2020confronting, lamb2026perspectives}. Ice-containing clouds (e.g., cirrus clouds) are particularly challenging to represent accurately due to the diversity of ice crystal habits (i.e., shapes) and poor understanding of microphysical processes governing their formation and evolution \cite{liou2016light, heymsfield2017cirrus}. In situ measurements from airborne field campaigns provide critical observational constraints on ice microphysical properties and processes \cite{mcfarquhar2017processing, lawson2001overview}. These campaigns are typically government funded and collect a diverse suite of atmospheric measurements, including a suite of cloud microphysical observations. Airborne measurements are often paired with additional co-located datasets, such as regional climate simulations and ground-based observations, enabling multi-scale analyses of cloud processes \cite{ehrlich2019comprehensive, mc3e-jensen2016midlatitude}.

Cloud particle imagers (CPI) are commonly included in airborne measurement suites. CPI probes are high-resolution optical imaging instruments that capture images of individual ice particles with a pixel resolution of $\sim$2.3~$\mu$m \cite{lawson2001overview}. Examples of CPI images are shown in Figure \ref{fig:cpi-examples}. Since its development in 1997 and first field deployment in 1999 \cite{lawson2001overview, glienke2020cloud}, the CPI has been used in more than 20 airborne campaigns \cite{przybylo2022classification, lawson2019review}. These measurements are valuable for ice microphysical parameterizations in atmospheric models. However, CPI observations remain disjointed across individual campaign archives with heterogeneous formats, metadata conventions, and processing levels. This fragmentation makes it difficult to conduct cross-campaign analyses of ice microphysical properties or to develop data-driven models requiring large labeled datasets.

Previous efforts have attempted to consolidate CPI data across campaigns \cite{przybylo2022classification, lawson2019review}, but these collections are not publicly accessible and often lack the accompanying environmental context necessary to improve microphysical understanding. Linking cloud particle imagery with co-located thermodynamic conditions (e.g., temperature, humidity) enables analyses of environmental controls on ice crystal habit and growth processes. Such analyses are crucial for constraining highly uncertain microphysical processes with observational evidence, yet the absence of a consolidated dataset remains a major barrier to conducting them at scale.

To address this limitation, we developed a multi-campaign dataset that combines CPI images with co-located thermodynamic and auxiliary measurements. The resulting dataset contains $\sim$3.2 million particle images from 12 airborne field campaigns, along with synchronized observations of air temperature, pressure, humidity, location, wind speed and direction, eddy dissipation rate, and ice particle size. Along with the CPI images themselves, lower-dimensional latent embeddings of the CPI images are also included to facilitate analysis with a uniform, tabular data structure. By consolidating these observations into a standardized and publicly accessible format, this dataset enables cross-campaign analyses of ice microphysics and supports the development of data-driven models that work best with highly structured, large datasets. The dataset is designed to support studies of ice crystal habit, investigation of microphysical growth processes, microphysical parameterization, and machine learning methods using in situ measurements.

\section{Methods}

\subsection{Input data}
In this paper, a ``campaign'' is defined as one unique series of aircraft deployments. CRYSTAL-FACE is split into two campaigns (NASA WB-57 and UND Citation), so the 15 campaigns here come from 14 broad field campaigns. This initial release of ICE-T has 15 campaigns with environmental data (tier L0), 12 of which have CPI imagery (tier L1), and 11 of which have all core variables present (tier L2).

\subsubsection{Field campaigns}
This dataset incorporates environmental measurements from 15 airborne campaigns, 12 of which include CPI observations, conducted across a range of geographic regions and meteorological conditions. These campaigns span multiple cloud regimes, including tropical convective anvils, midlatitude cirrus, Arctic mixed-phase clouds, and deep convective systems. The diversity of sampled environments enables cross-regime analysis of ice microphysical processes under varying thermodynamic conditions.

CRYSTAL-FACE (Cirrus Regional Study of Tropical Anvils and Cirrus Layers Florida Area Cirrus Experiment) sampled tropical convective outflow and cirrus clouds off the coast of Florida \cite{jensen2004mission}. ATTREX (Airborne Tropical Tropopause Experiment) measured thin cirrus and subvisible cirrus clouds in the tropical tropopause layer over the western Pacific region near Guam \cite{attrex-jensen2017nasa}.

MACPEX (Midlatitude Airborne Cirrus Properties Experiment) and MIDCIX (Midlatitude Cirrus Experiment) measured midlatitude cirrus over the southern to Great Plains regions of the US \cite{macpex-1-rollins2014evaluation, midcix-davis2009comparison}. The ARM Spring Cloud IOP (hereafter ARM) campaign includes measurements of cirrus and altostratus clouds across the Southern Great Plains (SGP) site in Oklahoma \cite{heymsfield2002general}. 

ICE-L (Ice in Clouds Experiment – Layer Clouds) focused on ice formation processes in mixed-phase orographic wave and stratiform clouds over Colorado and Wyoming \cite{ice-l-heymsfield2011ice}. MPACE (Mixed-Phase Arctic Cloud Experiment) and ISDAC (Indirect and Semi-Direct Aerosol Campaign) sampled Arctic mixed-phase clouds over the North Slope of Alaska, with MPACE emphasizing cloud microphysics and radiative effects, and ISDAC focused on aerosol-cloud interactions \cite{mpace-verlinde2007mixed, mcfarquhar2011indirect}. AIRS II (Second Alliance Icing Research Study) was a multi-agency campaign (NRC, NASA, NSF/NCAR) conducted around Ottawa, Canada, and focused on aircraft icing, including supercooled drop formation and cloud glaciation in winter-storm clouds \cite{airs-ii-isaac2005first}.  

IPHEX (Integrated Precipitation and Hydrology Experiment) sampled orographic and convective systems over the southern Appalachian Mountains region \cite{barros2014nasa-iphex}. MC3E (Midlatitude Continental Convective Clouds Experiment) sampled deep convective systems and associated stratiform regions over the Southern Great Plains site in Oklahoma \cite{mc3e-jensen2016midlatitude}.

ESCAPE (Experiment of Sea Breeze Convection, Aerosols, Precipitation, and Environment) \cite{kollias2025experiment} measured convective, sea-breeze cloud, OLYMPEX (Olympic Mountains Experiment) \cite{olympex-houze2017olympic} measured orographic precipitating clouds, and POSIDON (Pacific Oxidants, Sulfur, Ice, Dehydration, and cONvection) \cite{POSIDON} measured tropical cirrus and convective outflow. CPI imagery for these three campaigns are not included in this release of the dataset due to current availability of data. 

\begin{figure}[htbp]
    \centering
    \includegraphics[width=\textwidth]{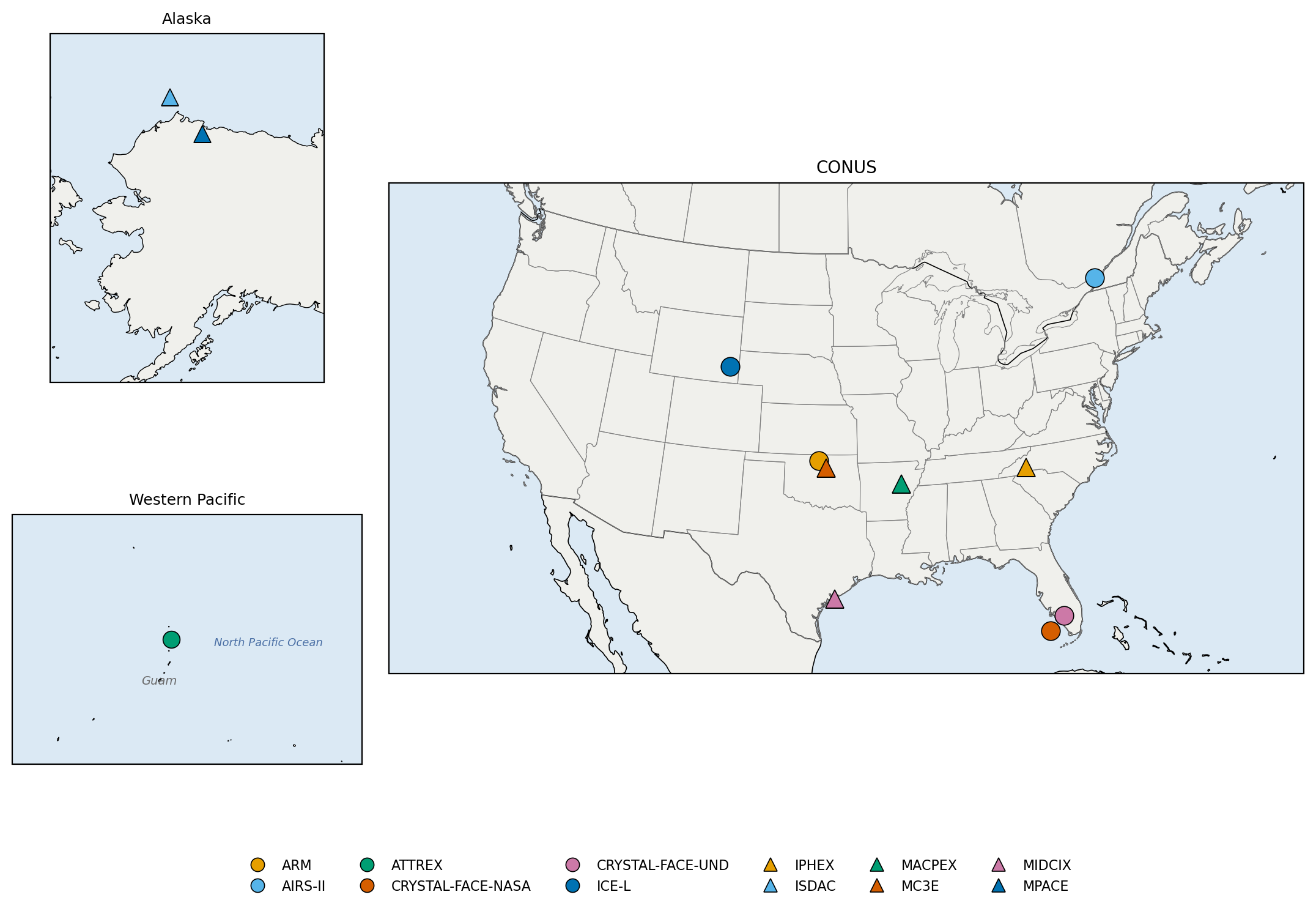}
    \caption{Map showing the general location of the 12 field campaigns with CPI imagery represented in this work.}
    \label{fig:campaign_location_map}
\end{figure}

\begin{figure}[htbp]
    \centering
    \includegraphics[width=\textwidth]{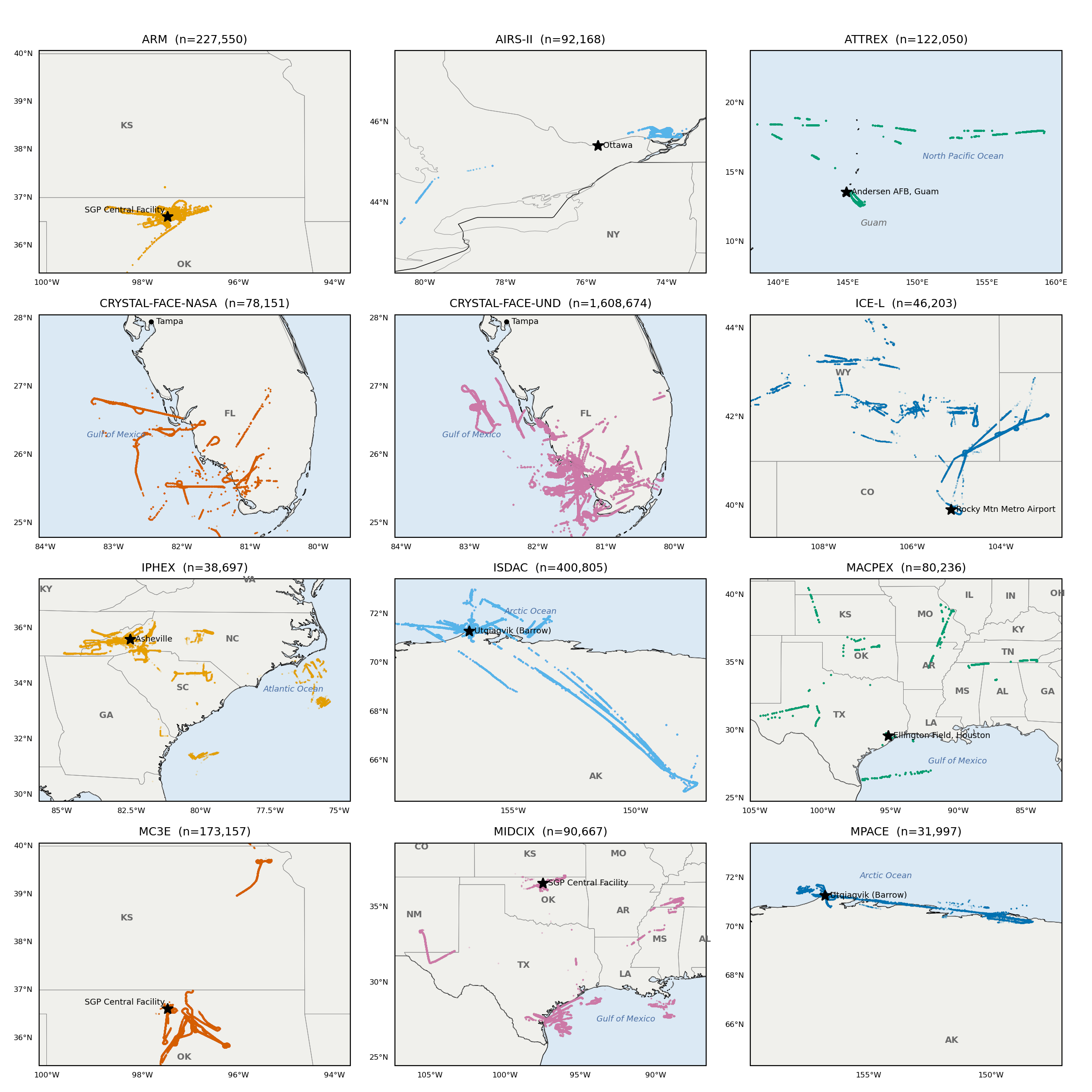}
    \caption{Zoomed-in maps showing the flight trajectories of each of the 12 field campaigns with CPI imagery. Each trajectory is composed of individual points where CPI images were sampled. The sample size in each subplot title refers to the number of CPI images with available GPS coordinates in the dataset.}
    \label{fig:campaign_flight_trajectories}
\end{figure}

\begin{figure}[htbp]
    \centering
    \includegraphics[width=\textwidth]{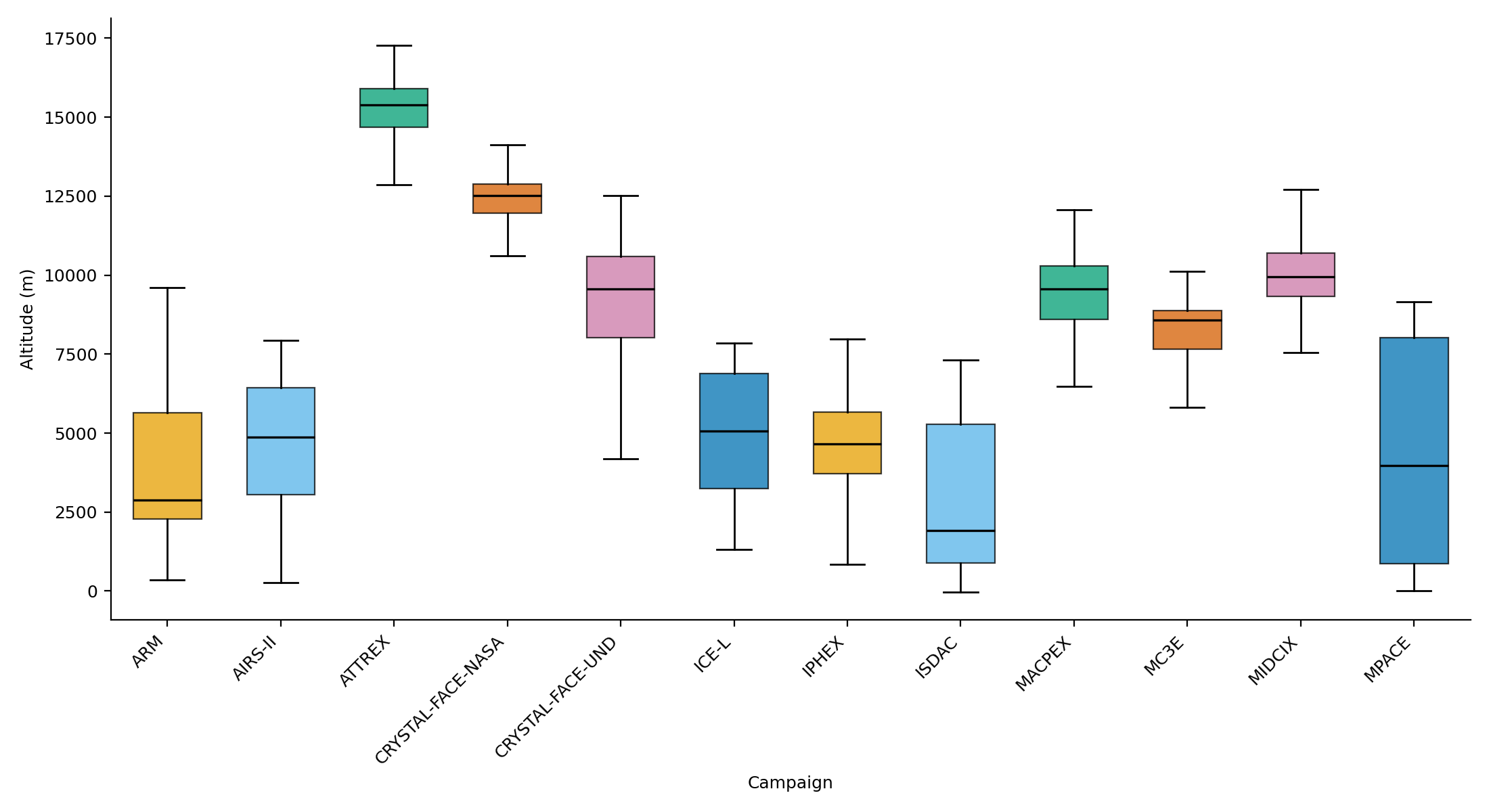}
    \caption{Boxplots showing the distributions of altitudes associated with the sampled CPI images for each of the 12 field campaigns with CPI imagery.}
    \label{fig:campaign_altitude_boxplot}
\end{figure}

A summary of all 15 campaigns, including time, location, funding, aircraft, and dominant cloud types, is provided in Table~\ref{tab:campaign-summary}. Figure \ref{fig:campaign_location_map} shows a map with general location of the 12 campaigns containing CPI imagery, Figure \ref{fig:campaign_flight_trajectories} shows a zoomed-in view of each field campaign flight trajectory, and Figure \ref{fig:campaign_altitude_boxplot} shows the distributions of altitudes associated with CPI images from each campaign.

\begin{table}[htbp]
\centering
\caption{Summary of the 15 airborne campaigns, including year(s), region, supporting agencies, aircraft platform, dominant cloud types, and the highest data tier reached. 12 campaigns carry CPI imagery and reach tier L1. Three campaigns are environmental-only in this release (L0), and their CPI imagery is planned for a future release. Data tiers described in Table \ref{tab:data-tiers}.}
\label{tab:campaign-summary}

\footnotesize
\setlength{\tabcolsep}{3pt}
\renewcommand{\arraystretch}{1.1}

\begin{tabular}{@{}
  >{\raggedright\arraybackslash}p{0.15\linewidth}   
  >{\centering\arraybackslash}p{0.085\linewidth}    
  >{\raggedright\arraybackslash}p{0.165\linewidth}  
  >{\raggedright\arraybackslash}p{0.14\linewidth}   
  >{\raggedright\arraybackslash}p{0.13\linewidth}   
  >{\raggedright\arraybackslash}p{0.185\linewidth}  
  >{\centering\arraybackslash}p{0.06\linewidth}     
@{}}
\toprule
\textbf{Campaign} &
\textbf{Year(s)} &
\textbf{Region} &
\textbf{Agency} &
\textbf{Aircraft} &
\textbf{Dominant cloud types} &
\textbf{Tiers} \\
\midrule

\multicolumn{7}{@{}l}{\textit{Campaigns with CPI imagery (12)}} \\
\addlinespace[2pt]

ARM &
2000 &
Southern Great Plains, Oklahoma, USA &
DOE &
UND Citation II &
Cirrus, altostratus &
L0--L2 \\

AIRS-II &
2003--2004 &
Ottawa, Canada &
NASA, NRC, EC, NSF &
NSF/NCAR C-130 &
Mixed-phase, stratiform &
L0--L2 \\

ATTREX &
2011--2014 &
Tropical Pacific, Guam &
NASA &
Global Hawk &
Thin, subvisible cirrus &
L0--L2 \\

CRYSTAL-FACE-NASA\textsuperscript{a} &
2002 &
Southern Florida &
NASA &
WB-57 &
Tropical cirrus, convective anvils &
L0--L2 \\

CRYSTAL-FACE-UND\textsuperscript{a} &
2002 &
Southern Florida &
NASA &
UND Citation &
Tropical cirrus, convective anvils &
L0--L2 \\

ICE-L &
2007 &
Wyoming and Colorado, USA &
NSF &
NSF/NCAR C-130 &
Orographic, stratiform, mixed-phase &
L0--L2 \\

IPHEX &
2014 &
Southern Appalachians, USA &
NASA &
UND Citation II &
Orographic, convective precipitation &
L0--L2 \\

ISDAC &
2008 &
North Slope, Alaska, USA &
DOE, NRC, EC &
NRC Convair-580 &
Arctic mixed-phase &
L0--L2 \\

MACPEX &
2011 &
South and Midwest regions, USA &
NASA, NOAA, NSF &
WB-57 &
Midlatitude cirrus &
L0--L2 \\

MC3E &
2011 &
Southern Great Plains, USA &
NASA, DOE &
UND Citation II &
Deep convection, stratiform anvils &
L0--L2 \\

MIDCIX &
2004 &
South and Midwest regions, USA &
NASA, DOE &
WB-57 &
Synoptic, frontal cirrus &
L0--L2 \\

MPACE\textsuperscript{b} &
2004 &
North Slope, Alaska, USA &
DOE &
UND Citation II &
Arctic mixed-phase stratocumulus &
L0--L1 \\

\midrule
\multicolumn{7}{@{}l}{\textit{Environmental data only in this release (3); CPI imagery planned}} \\
\addlinespace[2pt]

ESCAPE &
2022 &
Houston, Texas, USA &
NSF, DOE, NRC &
SPEC Learjet &
Convective, sea-breeze clouds &
L0 \\

OLYMPEX &
2015--2016 &
Olympic Peninsula, Washington, USA &
NASA, NSF, EC &
UND Citation II &
Orographic precipitation &
L0 \\

POSIDON &
2016 &
Tropical western Pacific (Guam) &
NASA, NOAA &
WB-57 &
Tropical cirrus, convective outflow &
L0 \\

\bottomrule
\end{tabular}

\vspace{0.3em}

\begin{minipage}{\linewidth}
\scriptsize
\textsuperscript{a} CRYSTAL-FACE is treated as two campaigns (NASA WB-57 and UND Citation) because their data were archived and processed separately; the 15 campaigns in this table therefore originate from 14 broad field campaigns.

\textsuperscript{b} MPACE flew no water vapor instrument, so $S_i$ and $q_v$ are missing for every record and the campaign does not pass the L2 complete-case filter.

Agency abbreviations: DOE, U.S. Department of Energy; EC, Environment Canada; NASA, National Aeronautics and Space Administration; NOAA, National Oceanic and Atmospheric Administration; NRC, National Research Council Canada; NSF, National Science Foundation.
\end{minipage}

\end{table}

\subsubsection{CPI imagery and embeddings}
\begin{figure}[htbp]
    \centering
    \includegraphics[width=0.78\textwidth]{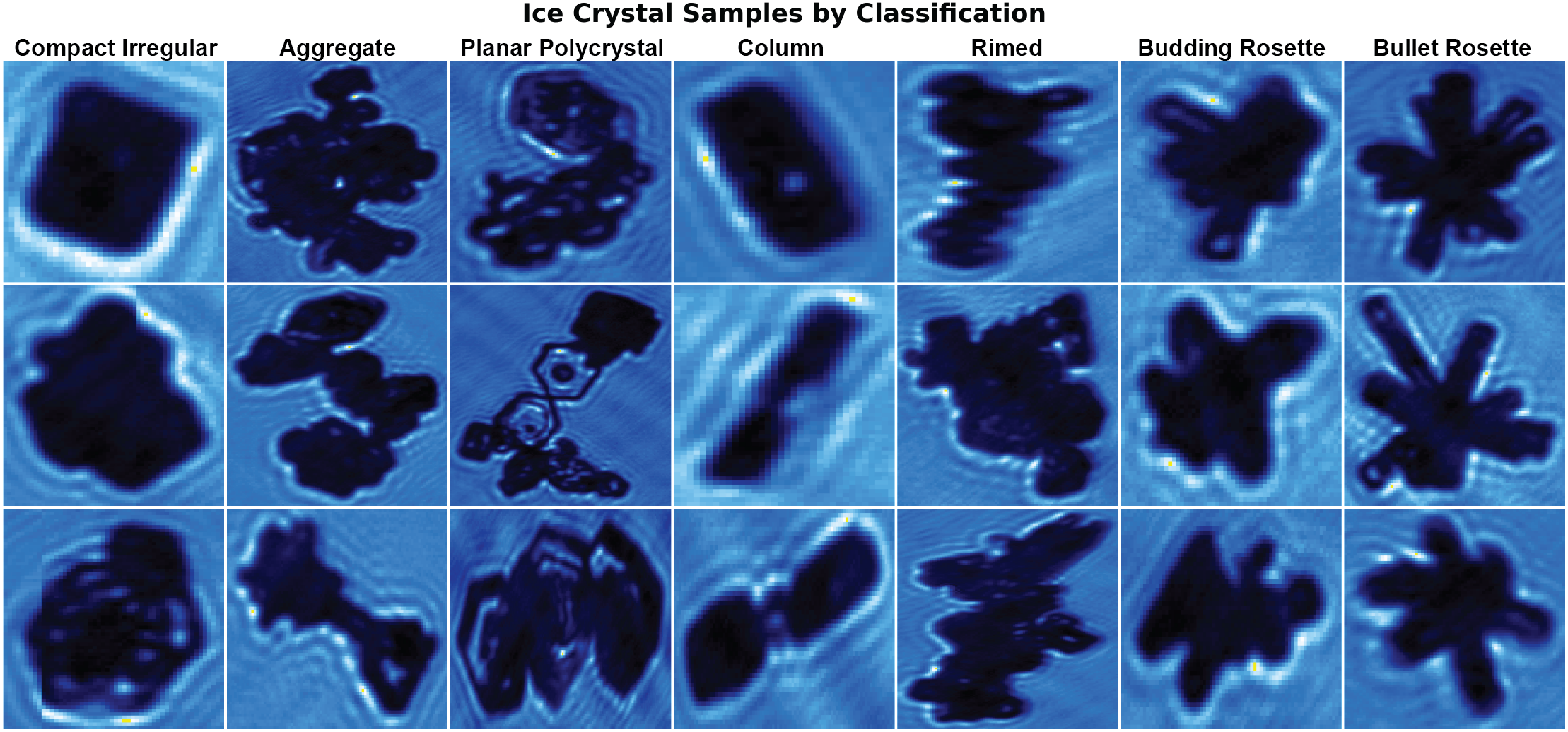}
    \caption{Sample CPI images categorized by habit.}
    \label{fig:cpi-examples}
\end{figure}

Cloud Particle Imager (CPI) probes are commercial, high-resolution optical imaging instruments that capture images of individual ice particles with a spatial resolution of $\sim$2.3~$\mu$m per pixel \cite{lawson2001overview}. Examples of CPI images are shown in Figure \ref{fig:cpi-examples}.

Raw CPI data and associated particle metadata were obtained from the campaign archives described above and were previously processed by Przybylo et al. \cite{przybylo2022classification}. Briefly, CPI ``sheets'' were extracted from the raw instrument data using either SPEC's proprietary CPIview software \cite{glienke2020cloud} or directly from campaign archives. Individual particle images were then automatically segmented from the sheet images using a connected-component algorithm. Przybylo et al. \cite{przybylo2022classification} resized the CPI images from their native resolution to 1000 $\times$ 1000 pixels. In this work, we further downsampled the 1000 $\times$ 1000 images to 224 $\times$ 224 pixels to reduce computational and memory requirements while retaining sufficient spatial resolution to preserve particle morphological features. The resulting CPI-only dataset contains approximately 3.2 million 224 $\times$ 224 images spanning the 12 field campaigns with CPI imagery in this release, and is publicly available along with the rest of the dataset at Ko et al. (2026) \cite{ko_2026_icet}. Further details on the CPI image processing pipeline are provided in Appendix A of Pryzybylo et al. (2022) \cite{przybylo2022classification}.

For a subset of these images, we also provide per-particle size, shape and habit features derived from the COCPIT processing pipeline \cite{przybylo2022classification}. The features fall into four groups: (i) particle size, given as maximum width and height in microns and an area-equivalent diameter; (ii) geometric shape descriptors computed from each particle's segmented contour, including circularity, solidity, complexity, roundness, perimeter-to-area ratio and the filled-circular-area ratio, together with the underlying contour and convex-hull perimeters and areas; (iii) a habit classification, consisting of the predicted class and the probability assigned to each of nine habit categories (aggregate, budding rosette, bullet rosette, column, compact irregular, fragment, planar polycrystal, rimed and sphere); and (iv) image-quality diagnostics such as blur and contrast. Of the 3.2 million CPI images, 937,238 (29.3\%) have a COCPIT feature record, and after joining to the environmental data 30.5\% of L1 rows and 29.0\% of L2 rows carry features. The shortfall is due to the processing history of COCPIT, in which classification and feature extraction were run independently and were not re-run after the image archive for a campaign had grown. As a result, coverage varies widely by campaign, from 2.8\% for MACPEX to 97.9\% for MIDCIX, and is below 20\% for ARM, ATTREX, ISDAC and MACPEX. We plan to provide a complete coverage of particle, shape, and habit features in future releases of ICE-T.

To facilitate the analysis of large volumes of CPI data, we also provide compact, low-dimensional learned representations of each CPI sample. Specifically, these embeddings are derived from a vision transformer (ViT) that was pre-trained on 3.2 million CPI images using a self-supervised learning method \cite{ko2025understanding, govindarajan2023dino}. We provide two tiers of embedding representations. The first is a backbone embedding vector, corresponding to the 384-dimensional CLS-token representation produced by the pre-trained ViT backbone. This embedding captures global, learned features of each CPI image. The second is a head embedding vector, a 64-dimensional representation produced by a small multilayer perceptron (MLP) head applied to the backbone representation downstream of pre-training. The head embedding provides a more compact representation of the learned image features and may be useful for applications where an even lower-dimensional representation is desirable. Full details of the self-supervised learning method, model architecture, and pre-training procedure are provided in Ko et al. (2025) \cite{ko2025understanding}.


\subsubsection{Thermodynamic and auxiliary measurements}
Co-located thermodynamic and auxiliary measurements were also included in the dataset. The dataset includes five core thermodynamic variables: air temperature ($T_a$), static pressure ($P_s$), supersaturation with respect to liquid water ($S_w$), supersaturation with respect to ice ($S_i$), and water vapor mixing ratio ($q_v$). Auxiliary measurements include navigation variables (latitude, longitude, altitude) and timestamp. 3-D wind variables ($U$, $V$, $W$) and eddy dissipation rate (EDR) were also included in the dataset when available as proxies for atmospheric turbulence and local dynamic conditions. 

One key challenge in constructing this dataset was determining which water vapor or humidity instrument to use or prioritize for each campaign. This was necessary because multiple water vapor instruments, with varying levels of accuracy and data quality, may have been deployed during the same flight. Water vapor and humidity measurements are crucial because they are necessary to estimate $S_i$, which is expected to play a key role in the formation and evolution of ice crystals \cite{koop2000water, airs-ii-bailey2009comprehensive, libbrecht2005physics}. Table \ref{tab:wv_instrument_specs} lists the various water vapor and humidity instruments used in this dataset, along with available specifications. 

\begin{table*}[htbp]
\centering
\begin{threeparttable}
\caption{Specifications of airborne water-vapor and humidity instruments
represented in the campaign datasets. Accuracy and response times are
representative values reported in the instrument literature or campaign
documentation and may vary among deployments.}
\label{tab:wv_instrument_specs}
\footnotesize
\renewcommand{\arraystretch}{1.25}
\begin{tabularx}{\textwidth}{
    >{\raggedright\arraybackslash}p{4.5cm}
    >{\raggedright\arraybackslash}X
    >{\raggedright\arraybackslash}p{1.8cm}
    >{\raggedright\arraybackslash}p{1.5cm}
}
\toprule
\textbf{Instrument} &
\textbf{Measurement Principle} &
\textbf{Accuracy} &
\textbf{Response Time} \\
\midrule

Diode Laser Hygrometer (DLH) &
Open-path diode laser absorption &
$\sim$5\% &
$\sim$1~s \\

NOAA-H$_2$O &
Dual-channel tunable diode laser absorption &
$\sim$5\% &
$\sim$1~s \\

UCATS-H$_2$O &
Near-infrared tunable diode laser absorption &
$\sim$5\% &
$\sim$1--2~s \\

JPL Laser Hygrometer (JLH) &
Near-infrared tunable diode laser absorption &
$\sim$10\% &
$\sim$1~s \\

Harvard Water Vapor, 2002 (HW) &
Lyman-$\alpha$ photofragment fluorescence &
$\sim$5\% &
5--10~s \\

Harvard Water Vapor, 2011 (HWV) &
Lyman-$\alpha$ fluorescence and tunable-diode-laser absorption &
$\sim$5\% &
$\sim$1~s \\

JPL Aircraft Laser Infrared Absorption Spectrometer (ALIAS) &
Closed-path multipass tunable diode laser absorption &
$\sim$10\% &
$\sim$3--30~s \\

Maycomm dual-path tunable diode laser hygrometer (MRTDL) &
Open-path, dual-path tunable diode laser absorption &
$\sim$5--10\% &
$\sim$1~s \\

Fast In-situ Stratospheric Hygrometer (FISH) &
Closed-cell Lyman-$\alpha$ photofragment fluorescence &
$\sim$5--8\% &
$\sim$1~s \\

Ophir TDL &
Closed-path tunable diode laser absorption &
– &
– \\

Lyman-$\alpha$ &
Lyman-$\alpha$ hygrometer; instrument identity unspecified &
$\sim$6\% &
$\sim$1~s \\

Chilled mirror &
Condensation on a temperature-controlled mirror &
$\pm$0.3--1$^\circ$C &
$\sim$2--30~s \\

Frost point &
Frost-point condensation measurement &
$\pm$0.3--0.5$^\circ$C &
$\sim$2--30~s  \\

\bottomrule
\end{tabularx}
\end{threeparttable}
\end{table*}

The final combined dataset includes a single column for each water vapor related quantities ($q_v$, $S_w$, $S_i$). In cases when multiple water vapor instruments were available, a campaign specific instrument priority ranking list was used to determine which data source to use. For each timestamp a water vapor measurement was available, the instrument with the highest ranking was used. If no valid water vapor measurement was available at a given timestamp, the corresponding value was treated as missing and represented as NaN in the dataset. Table \ref{tab:h2o-ranking} shows the water vapor instrument rankings used for the final dataset presented in this work. Our data processing code utilizes a user configuration file so users can modify the instrument priority rankings and regenerate the combined dataset according to their preferences. Further details about assumptions or calculations made to estimate $q_v$, $S_w$, and $S_i$ from different measurements are specified in Section \ref{dataset-construction-qc}.

\begin{table}[htbp]
  \centering
  \caption{Campaign-specific water-vapor instrument priority rankings
    used to construct the $q_v$, $S_w$, and $S_i$ columns. For each
    timestamp, the highest-ranked instrument with a valid reading was
    used. Lower-ranked instruments were used only when higher-ranked
    ones were unavailable.}
  \label{tab:h2o-ranking}
  \begin{tabular}{ll}
    \toprule
    Campaign & Ranking (highest to lowest priority) \\
    \midrule
    ARM                         & Chilled mirror \\
    AIRS-II                     & Chilled mirror \\
    ATTREX                      & DLH, NOAA, UCATS \\
    CRYSTAL-FACE-NASA           & JLH, HW, ALIAS \\
    CRYSTAL-FACE-UND            & Lyman-alpha (unspec.), Chilled mirror \\
    ESCAPE                      & Chilled mirror \\
    ICE-L                       & Chilled mirror, MRTDL \\
    IPHEX                       & Chilled mirror, Ophir TDL \\
    ISDAC                       & Chilled mirror \\
    MACPEX                      & HWV, DLH, JLH, FISH \\
    MC3E                        & DLH \\
    MIDCIX                      & JLH \\
    MPACE\textsuperscript{a}    & -- \\
    OLYMPEX                     & Frost point \\
    POSIDON                     & DLH \\
    \bottomrule
  \end{tabular}

  \vspace{0.5em}
  \begin{minipage}{\textwidth}
    \footnotesize
    \textsuperscript{a} No water-vapor data was readily available for MPACE \\
    \vspace{0.3em}

  \end{minipage}
\end{table}

Here we also report ranges of uncertainty for other environmental and auxiliary measurements reported in the dataset. Standard airborne meteorological systems typically measure free-stream pressure and temperature with accuracies of approximately $\pm 0.3$~hPa and $\pm 0.3\,^{\circ}$C, respectively. Wind speed generally has an accuracy of approximately $\pm 1$~m\,s$^{-1}$, although accuracy may vary among individual components and campaigns. Navigation accuracy varies by campaign and GPS/INS system, typically on the order of meters to tens of meters under nominal conditions, though position uncertainty can degrade to the kilometer scale during GPS-outage periods. Eddy dissipation rate is derived from high-rate turbulence and wind measurements, but a campaign-specific uncertainty is not generally available. Representative estimates of relative standard deviation from the literature range from approximately 4--10\%, depending on time integration \cite{meymaris2019ncar, sharman2014description}. 

\subsection{Dataset construction and quality control}\label{dataset-construction-qc}

Environmental measurements and CPI image records were retrieved from 15 airborne field campaigns spanning 2000 to 2022. Raw files came from three public archive systems: NASA's Earth Science Project Office (ESPO) archive, the NCAR Earth Observing Laboratory (EOL) data archive, and the DOE Atmospheric Radiation Measurement (ARM) Data Center. Each campaign's files were downloaded directly from its official archive in their native format, and no intermediate or reprocessed data source was used.

Each campaign has a dedicated parser that reads its native raw format and converts it to a common column schema. This step renames instrument fields, converts units, and replaces campaign-specific fill values with missing-value markers before any calculation is performed on the data. Ice supersaturation and water vapor mixing ratio are then clipped to physically plausible ranges: supersaturation values outside $-1$ to $2$ and negative mixing ratios are treated as instrument artifacts rather than real measurements. These bounds act on values that have already passed instrument-level validity checks, described below, so they remove only a small residual. In total, this affects less than 0.1\% of the supersaturation and mixing ratio values.

Every timestamp is rounded to the nearest whole second. This rounded timestamp is the key used both to combine different instruments within a campaign and to pair each CPI particle image with its environmental measurement. All of these merges are exact-second matches. No nearest-neighbor or time-tolerance matching is used at any stage. A particle image with no environmental reading at its exact second is left unmatched rather than paired with a nearby but non-simultaneous value. This design was adopted deliberately, after an earlier tolerance-based approach was found to inflate a level of time resolution the raw data did not actually have.

Ice supersaturation and water vapor mixing ratio are computed from a single common thermodynamic basis rather than from each instrument's own onboard calculation, so that values are comparable across campaigns regardless of which raw humidity quantity (frost point, relative humidity, or vapor mixing ratio) the source instrument reported. Saturation vapor pressure over ice, $e_{s,ice}$, is calculated using the Murphy and Koop (2005) formulation \cite{murphy2005review}:

\begin{equation}
  e_{s,ice}(T) = \exp\left(9.550426 - \frac{5723.265}{T} + 3.53068\ln T - 0.007283\,T\right),
  \label{eq:es-ice}
\end{equation}
where $T$ is temperature in Kelvin. Ice supersaturation $S_i$ is then
\begin{equation}
  S_i = \frac{e}{e_{s,ice}(T)} - 1,
  \label{eq:si}
\end{equation}

where $e$ is the ambient water vapor pressure. Depending on which raw
quantity a given campaign provides, $e$ is obtained either from the
frost point temperature ($e = e_{s,ice}(T_{frost})$) or from a
volumetric mixing ratio in parts per million ($e = \mathrm{ppmv}/10^{6}
\cdot P$, where $P$ is ambient pressure).

Liquid-water supersaturation $S_w$ is not measured directly. It is derived from $S_i$ and temperature:

\begin{equation}
  S_w = (1+S_i)\,\frac{e_{s,ice}(T)}{e_{s,liq}(T)} - 1,
  \label{eq:sw}
\end{equation}
using the Murphy and Koop (2005) formulation for saturation vapor
pressure over liquid water, $e_{s,liq}$. Water vapor mass mixing ratio
$q_v$ (in g/kg) is calculated as
\begin{equation}
  q_v = 1000 \, \epsilon \, \frac{e}{P - e},
  \label{eq:qv}
\end{equation}

where $\epsilon = 18.015/28.964 \approx 0.6220$ is the ratio of the molar mass of water to that of dry air. As noted above, $S_i$ is clipped to the range $[-1, 2]$ and $q_v$ is not allowed to fall below zero, consistent with the physical bounds of these quantities.

\subsection{Data harmonization}
The 15 campaigns used different raw file formats, instrument naming conventions, and units. To make the combined dataset usable, every campaign's data was converted into one common schema before being merged. All variables use the same units and naming convention across campaigns: temperature in Celsius, pressure in hectopascals, altitude in meters, and all timestamps in Coordinated Universal Time. Any campaign whose raw archive recorded time in a local time zone was converted accordingly.

Several campaigns flew more than one water vapor instrument at the same time. Rather than average across instruments with different measurement principles, each campaign uses a fixed priority order to select the best available reading at each timestamp, falling back to a lower-priority instrument only when a higher-priority one is missing. Every individual instrument's reading is also kept in its own column, so the source of each campaign's combined supersaturation and mixing ratio value remains traceable. Turbulence intensity, reported in different raw unit conventions across campaigns, was likewise converted to a single standard unit, the cube root of the eddy dissipation rate, $\epsilon^{1/3}$, in $\mathrm{m^{2/3}\,s^{-1}}$ (ICAO/WMO standard), so it can be compared directly across campaigns.

\begin{figure}[htbp]
\centering
\includegraphics[width=\textwidth]{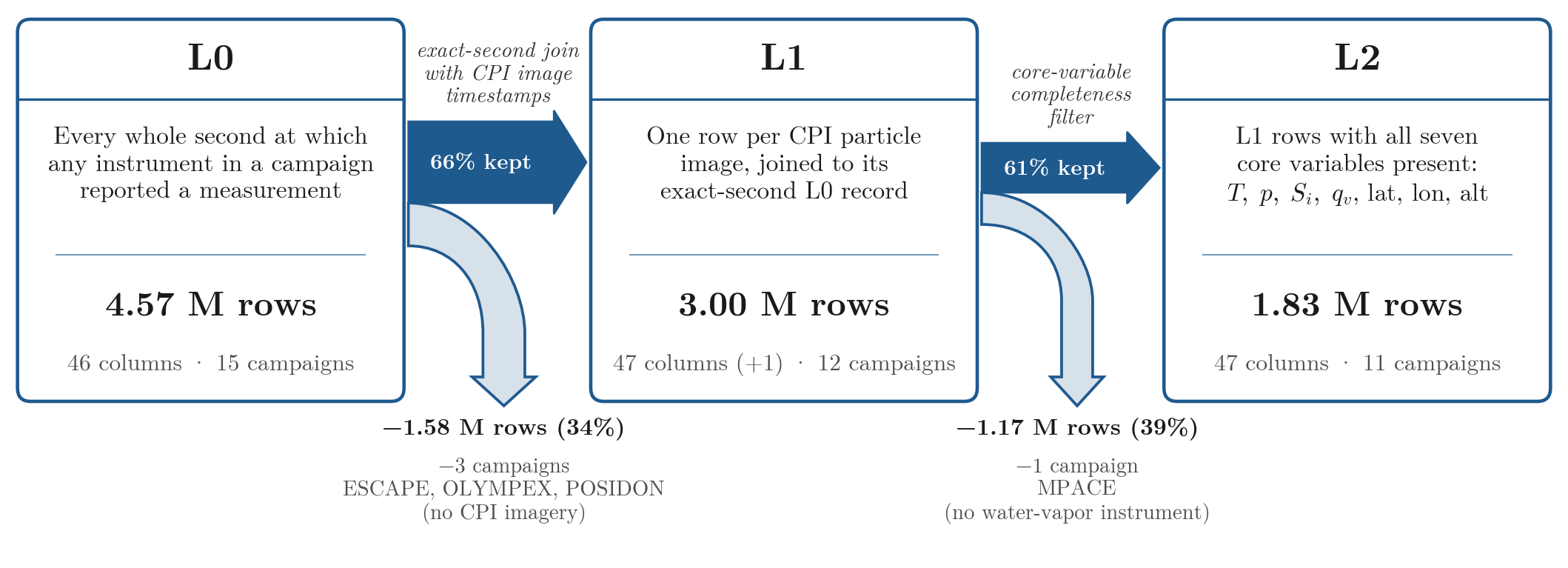}
\caption{Overview of the three data tiers from raw campaign archives. L0 is the union of every instrument's timestamps within a campaign. L1 adds one row per CPI particle image by joining each campaign's image timestamps to L0 at the exact same second, so an image with no environmental reading at its second contributes no row. L2 restricts L1 to rows where all seven core thermodynamic and position variables are present, giving a complete-case subset for analyses that require every variable simultaneously. Three campaigns (ESCAPE, OLYMPEX, POSIDON) carry environmental data only and are absent from L1 and L2 for that reason; MPACE reaches L1 but flew no water vapor instruments.}
\label{fig:data-tiers-schematic}
\end{figure}

The harmonized data are organized into three tiers, shown schematically in Figure \ref{fig:data-tiers-schematic} and summarized in Table \ref{tab:data-tiers}. The first tier, L0, is a multivariate environmental time series: it includes every whole second where any instrument in a campaign reported a measurement, so its native time resolution varies by campaign and by which instruments were operating at a given moment. The second tier, L1, adds one row for each CPI particle image, produced by joining each campaign's image timestamps to its own L0 record at the exact same second, as described above. In this release, three campaigns (ESCAPE, OLYMPEX, POSIDON) have environmental data only and therefore contribute to L0 but not to L1 or L2. Their CPI imagery is planned for a future release; adding it will extend L1 and L2 without altering L0. The third tier, L2, restricts L1 to rows where seven core variables are all present at once: air temperature, pressure, ice supersaturation, water vapor mixing ratio, latitude, longitude, and altitude. This complete-case filter drops one further campaign (MPACE) entirely, since it flew no water vapor instrument and therefore has no valid supersaturation or mixing ratio values, reducing the number of campaigns from 12 to 11.

\begin{table}[htbp]
\centering
\caption{Summary of the three data tiers. Row and column counts reflect
  the full 15-campaign (L0) or applicable-campaign (L1, L2) dataset.}
\label{tab:data-tiers}
\begin{tabular}{@{}lp{0.5\textwidth}rrr@{}}
\toprule
Tier & Definition & Rows & Columns & Campaigns \\
\midrule
L0 & Every whole second where any instrument in a campaign reported a measurement & 4,572,581 & 46 & 15 \\
L1 & One row per CPI particle image, joined to its exact-second L0 record & 2,997,447 & 47 & 12 \\
L2 & L1 filtered to rows with all seven core thermodynamic variables present & 1,828,818 & 47 & 11 \\
\bottomrule
\end{tabular}
\end{table}

\section{Data Records}
The combined dataset is available at Ko et al. (2026) \cite{ko_2026_icet}. It is distributed as three files in Apache Parquet format, a columnar file format that preserves each column's data type and compresses efficiently at the scale of this dataset. This is release v1.0, containing 15 campaigns. Future releases will add additional campaigns and CPI imagery.

\subsection{File structure}\label{section:file-structure}
The dataset consists of three related files, built one from another in sequence and described in full in the Methods section (Table~\ref{tab:data-tiers} and Figure~\ref{fig:data-tiers-schematic}):

\begin{itemize}
  \item \texttt{combined\_env\_data\_L0.parquet} (tier L0, 15 campaigns): an environmental time series. Each row is one whole second from one campaign at which at least one instrument reported a measurement.
  \item \texttt{combined\_env\_data\_L1.parquet} (tier L1, 12 campaigns): one row per CPI particle image, with that image's environmental measurement attached from the same second in L0. Images captured in the same second share one environmental record.
  \item \texttt{combined\_env\_data\_L2.parquet} (tier L2, 11 campaigns): the subset of L1 where every core thermodynamic and position variable is present at once, intended for analyses that need a complete case on every row.
  \item \texttt{combined\_env\_data\_L1\_cocpit.parquet}: tier L1 with particle size, geometric, and habit features from COCPIT v1.4.0 added, joined on \texttt{cpi\_filename}. Approximately 30\% of rows have a matched COCPIT feature row.
  \item \texttt{combined\_env\_data\_L2\_cocpit.parquet}: tier L2 with the same COCPIT features added, joined on \texttt{cpi\_filename}.
  \item \texttt{cpi\_images.zarr} (12 campaigns): the combined CPI image dataset, stored as a single Zarr store for efficient chunked access. Images are linked to the L1 and L2 tables through the \texttt{cpi\_filename} field.
\end{itemize}

All three files share the same column naming and units, described below; L1 and L2 add one additional column, \texttt{cpi\_filename}, that L0 does not have.

\subsection{Field definitions}
Most columns are self-explanatory physical quantities in standard units. Table~\ref{tab:field-definitions} defines every column whose name, unit, or convention would not be obvious without explanation.

\begin{table}[htbp!]
\centering
\small
\renewcommand{\arraystretch}{1.25}
\caption{Dataset fields. Supersaturations are dimensionless: zero is
  saturation, positive is supersaturated, negative is subsaturated.}
\label{tab:field-definitions}
\begin{tabularx}{\textwidth}{@{}>{\raggedright\arraybackslash}p{0.25\textwidth}>{\raggedright\arraybackslash}X@{}}
\toprule
Field & Definition \\
\midrule
\texttt{Timestamp} & UTC time, rounded half-up to the whole second. \\
\texttt{Campaign} & Field campaign name (e.g.\ \texttt{ATTREX}). \\
\texttt{source\_file} & Raw archive file the row was read from. \\
\texttt{cpi\_filename} & (L1, L2 only) CPI particle image this row
  represents. Images captured in the same second share one environmental
  record. \\
\texttt{Tair\_C}, \texttt{P\_hPa}, \texttt{Alt\_m} & Air temperature
  ($^\circ$C), static pressure (hPa), altitude (m). \\
\texttt{Lat}, \texttt{Lon} & Latitude and longitude (decimal degrees). \\
\texttt{Si} & Ice supersaturation (Methods). Values outside $[-1, 2]$ are
  set to missing. \\
\texttt{Sw} & Liquid-water supersaturation, derived from \texttt{Si} and
  \texttt{Tair\_C}. \\
\texttt{qv} & Water vapor mass mixing ratio (g\,kg$^{-1}$ dry air).
  Negative values are set to missing. \\
\texttt{Si\_<instrument>}, \texttt{qv\_<instrument>} & \texttt{Si} and
  \texttt{qv} from one named instrument (e.g.\ \texttt{Si\_DLH},
  \texttt{qv\_chilled\_mirror}). \texttt{Si} and \texttt{qv} take each
  campaign's highest-ranked available instrument at each timestamp; the
  per-instrument columns preserve the source. Per-campaign instrument
  lists are in the companion inventory. \\
\texttt{Wind\_U\_ms}, \texttt{Wind\_V\_ms} & Horizontal wind components
  (m\,s$^{-1}$); 12 of 15 campaigns. \\
\texttt{Wind\_W\_ms} & Vertical wind (m\,s$^{-1}$); 14 of 15 campaigns
  (all but MIDCIX). \\
\texttt{EDR\_m23s1} & Eddy dissipation rate $\epsilon^{1/3}$
  (m$^{2/3}$\,s$^{-1}$, ICAO/WMO standard); 8 campaigns. Converted from
  the two raw conventions in the source data (log$_{10}$ of $\epsilon$ in
  kW\,kg$^{-1}$; $\epsilon^{1/3}$ in cm$^{2/3}$\,s$^{-1}$). \\
\bottomrule
\end{tabularx}
\end{table}

\subsection{Original data sources}\label{subsection-original-data-sources}
The raw campaign archives underlying this dataset are listed below. Five of the 15 campaigns have a formal DOI on record. The remaining 10 campaigns are cited by their archived data access page, since no DOI was available at the time of building this dataset. Note that the NASA ESPO Data Archive is undergoing a major and some archived data is not publicly accessible as of November 2026. 

\begin{enumerate}
  \item ARM: \url{https://adc.arm.gov/discovery/results/iopShortName::sgp2000sprcloud} (last accessed 12 November 2026).
  \item AIRS-II: \url{https://data.eol.ucar.edu/dataset/201.001} (last accessed 12 November 2026).
  \item ATTREX: \url{https://espoarchive.nasa.gov/archive/browse/attrex} (last accessed 12 November 2026).
  \item CRYSTAL-FACE-NASA: \url{https://doi.org/10.26023/W03B-DPBV-210W}
  \item CRYSTAL-FACE-UND: \url{https://doi.org/10.26023/W03B-DPBV-210W}
  \item ESCAPE: \url{https://doi.org/10.26023/DW2F-R2DK-WQ00}
  \item ICE-L: \url{https://doi.org/10.5065/D647485N}
  \item IPHEX: \url{https://doi.org/10.5067/GPMGV/IPHEX/MULTIPLE/DATA201}
  \item ISDAC: \url{https://www.archive.arm.gov/data/isdac2008/strapp-convair_bulk/CommaDelimited/} (last accessed 5 May 2026).
  \item MACPEX: \url{https://espoarchive.nasa.gov/archive/browse/macpex} (last accessed 12 November 2026).
  \item MC3E: \url{https://espoarchive.nasa.gov/archive/browse/mc3e} (last accessed 2 June 2026).
  \item MIDCIX: \url{https://espoarchive.nasa.gov/archive/browse/midcix} (last accessed 12 November 2026).
  \item MPACE: \url{https://iop.arm.gov/2004/nsa/mpace/poellot-citation} (last accessed 12 November 2026).
  \item OLYMPEX: \url{https://espoarchive.nasa.gov/archive/browse/olympex} (last accessed 5 May 2026).
  \item POSIDON: \url{https://espoarchive.nasa.gov/archive/browse/posidon} (last accessed 12 November 2026).
\end{enumerate}

\section{Technical Validation}\label{technical-validation}

\subsection{Reproducibility}
The entire construction pipeline was independently rerun from the raw campaign archives, with no manual intervention, and compared against a prior known successful data builds. Every row count reproduced exactly: L0, L1, and L2 each matched their prior baseline to the row, across all 15 campaigns. All nine automated quality control checks (see Table~\ref{tab:qc-results}) also reproduced their exact flag counts, and the CPI-to-environmental-data fusion rate was reproducible. This confirms the pipeline has no hidden source of non-determinism, such as unordered sets, a file ordering dependence, or a floating-point accumulation order that differs between runs.

\subsection{Automated quality control results}
Nine automated quality control checks are run against every dataset build. These checks test for out-of-range physical values, internal consistency between related variables such as mixing ratio and saturation, sensors stuck at a constant value, unconverted fill values, disagreement between independent instruments measuring the same quantity, per-flight data coverage, timestamp irregularities, and vertical profile plausibility against a standard atmosphere. A final check re-examines the small number of severe supersaturation flags using independent liquid water content measurements where available.

In the current dataset build, these checks together flag a negligible fraction of records, well under 2\% combined. The two largest categories are internal-consistency flags (mostly water vapor mixing ratio mildly exceeding its saturation value inside cloud) and a small set of cold temperature supersaturation values. This could reflect either instrument hysteresis or real cirrus supersaturation near the homogeneous freezing threshold \cite{kramer2020microphysics}. These records are retained in the dataset and flagged rather than removed, pending future verification. Table~\ref{tab:qc-results} gives the latest flag counts for the nine automated checks.

\begin{table}[htbp]
\centering
\caption{Automated quality control (QC) results.}
\label{tab:qc-results}
\begin{tabular}{@{}clrr@{}}
\toprule
Check & Description & Flags & Campaigns affected \\
\midrule
QC1 & Physical range checks & 4 & 1 \\
QC2 & Internal consistency & 80{,}662 & 12 \\
QC3 & Stuck sensor / temporal continuity & 365 & 6 \\
QC4 & Fill / sentinel value detection & 0 & 0 \\
QC5 & Inter-instrument cross-validation & 0 & 0 \\
QC6 & Per-flight coverage audit & 68 & 10 \\
QC7 & Timestamp quality & 2 & 1 \\
QC8 & Vertical profile plausibility & 6 & 3 \\
QC9 & Liquid water content cross-check & 1{,}422 & 2 \\
\bottomrule
\end{tabular}
\end{table}

\subsection{CPI to environmental data matching}
Of $\sim$3.2M CPI particle images across the 12 campaigns that carry imagery, $\sim$3M ($\sim$94\%) matched an environmental measurement at the exact same second, and $\sim$1.83M ($\sim$57\%) additionally had both air temperature and ice supersaturation present at that second. The unmatched fraction reflects gaps between when the CPI camera was powered on and when the aircraft's other instruments were recording, concentrated in a small number of specific flight dates, rather than a processing error. This was confirmed by checking the original archive directly for the campaigns with the largest gaps and finding the raw files themselves to be complete.

\subsection{Inter-instrument cross-validation}
Across the five campaigns with redundant hygrometers, nine instrument pairs were compared on seconds where both instruments reported an ice supersaturation value. Correlations were high for every pair ($r > 0.85$), and seven of the nine pairs agreed to within 0.06 in mean bias. Two pairs departed from this: MACPEX DLH vs.\ JLH (bias $+0.34$, slope 1.34) and IPHEX chilled mirror vs.\ Ophir tunable diode laser (bias $+0.30$, i.e.\ the Ophir reads drier). For IPHEX the slope of 1.54 indicates that the offset grows with $S_i$ rather than being constant, so a single additive correction would not remove it. The standard deviation of the IPHEX difference, derived from the RMSE and bias, is about 0.14. The 0.32 dry-bias estimate to which this result was compared was produced by earlier internal diagnostics of this dataset and is not an externally published figure, and the proposed cause (inlet losses in the closed-path sampling cell near $0^{\circ}$C) is suspected, not confirmed. The automated cross-validation check flags only pairs with $|r| < 0.5$, so it raised no flags; agreement in correlation should not be read as absence of bias. These statistics describe only the seconds when both instruments reported, which need not be representative of all sampled conditions.

\begin{table}[ht]
\centering
\small
\caption{Pairwise comparison of simultaneous $S_i$ measurements from campaigns that flew more than one comparable water-vapor instrument. Bias is instrument A minus instrument B, computed over the $n$ seconds where both reported, $r$ is the Pearson correlation, and slope is the least-squares fit of A on B.}
\label{tab:crossval}
\begin{tabular}{llrrrrr}
\toprule
Campaign & A vs.\ B & $n$ & Bias & RMSE & $r$ & Slope \\
\midrule
MACPEX    & HWV vs.\ DLH         & 8,570   & $-0.009$ & 0.030 & 0.997 & 0.97 \\
MACPEX    & HWV vs.\ JLH         & 31,644  & $+0.020$ & 0.147 & 0.930 & 1.00 \\
MACPEX    & DLH vs.\ JLH         & 6,252   & $+0.343$ & 0.370 & 0.860 & 1.34 \\
ATTREX    & DLH vs.\ NOAA        & 382,594 & $-0.005$ & 0.077 & 0.978 & 0.96 \\
ATTREX    & DLH vs.\ UCATS       & 276,623 & $+0.008$ & 0.219 & 0.850 & 0.76 \\
ATTREX    & NOAA vs.\ UCATS      & 245,559 & $+0.030$ & 0.198 & 0.865 & 0.84 \\
IPHEX     & Chilled mirror vs.\ Ophir TDL & 192,924 & $+0.303$ & 0.334 & 0.987 & 1.54 \\
ICE-L     & Chilled mirror vs.\ MRTDL     & 182,937 & $+0.038$ & 0.112 & 0.944 & 1.00 \\
CRYSTAL-FACE-NASA & JLH vs.\ HW  & 14,900  & $+0.056$ & 0.097 & 0.986 & 1.06 \\
\bottomrule
\end{tabular}
\end{table}

\subsection{Effect of physical bounds}
The physical bounds described in Section \ref{dataset-construction-qc}  should be read as the fraction removed by a final hard constraint, not as the fraction of raw readings that were implausible. Each campaign's parser already screens for values that are physically invalid before supersaturation and mixing ratio are computed, including non-positive water vapor readings, temperature and pressure outside instrument ranges, and frost points above air temperature. We re-ran the screening pipeline with upstream data checks progressively disabled and we find that with all of them disabled, 1.2\% of supersaturation values fall outside $[-1, 2]$ and 1.95\% of mixing ratios are negative, compared to less than 0.1\% in the final dataset. The additional out-of-range values are concentrated in a few sources: ATTREX (non-positive readings from three hygrometers), ARM (hygrometer frost point exceeding air temperature), POSIDON (non-positive DLH readings), and ICE-L (relative humidity outside its valid range). Fill values and quality flags supplied by original data sources are applied before all of these checks and are not included in this comparison.

\subsection{Limitations}
Here, we highlight several limitations of ICE-T. The most apparent limitation is the sparse and uneven distribution of data, both spatially and temporally. This is partly inherent to in situ measurements, which are subject to sampling biases arising from the practical constraints of airborne observations. Data coverage is also influenced by campaign-specific experimental designs and scientific objectives. Consequently, users should exercise caution when interpreting downstream analyses that aggregate observations across campaigns, as differences in sampling coverage and observational priorities may influence the resulting statistics.

Another factor is the availability and processing status of data at the time of dataset construction. In some cases, certain measurements may be entirely absent, limiting the potential for future inclusion. In other cases, data are available in the raw archives but have not yet been processed and incorporated into the ICE-T data pipeline. For example, CPI data for ESCAPE, OLYMPEX, and POSIDON are available in the campaign archives but they have not yet been processed and integrated into the current release. We anticipate that future versions of ICE-T will continue to fill in these gaps as additional available data and processed, validated, and integrated into the pipeline.

A further limitation is the lack of standardized instrument uncertainty information in the raw data. With the exception of certain data files distributed in ICARTT format, structured instrument uncertainty information is limited. Given the incomplete and inconsistent nature of instrument uncertainty reporting, we chose not to include this information this current release of the dataset. We may revisit this in the future, following reassessment of the availability, consistency, and utility of instrument uncertainty metadata. 

We also acknowledge limitations associated with the CPI embeddings. Although lower dimensional embeddings are useful tools for efficient, large-scale analyses, they are inherently loss representations of the original data. Therefore, it is possible that important information present in the original CPI images may not be preserved in the embeddings. Users should exercise proper judgment and expert corroboration when interpreting scientific results based on these compressed embeddings.

Finally, the current release represents only a subset of the airborne field campaigns and instrument platforms that capture ice crystal imagery. In addition to other campaigns with CPI measurements, datasets from complementary optical imaging instruments, such as 2DS and PHIPS, represent promising opportunities for future expansion. We emphasize that ICE-T is intended to be an evolving resource, with future releases expanding campaign and instrument coverage while improving the completeness, consistency, and validation of the integrated in situ ice microphysical observations.

\section{Data Availability}\label{data-availability}
The combined dataset described in this paper is available at Ko et al. (2026) \cite{ko_2026_icet}. The five parquet files described Section \ref{section:file-structure} are located in this repository. The reduced-size CPI imagery are also available as a single \texttt{zarr} data store. The original campaign archives this dataset was built were publicly available from their respective sources listed in Section \ref{subsection-original-data-sources}.

\section{Code Availability}\label{code-availability}
All custom code used to retrieve, parse, standardize, and quality control the data described in this paper is available at Ko et al. (2026) \cite{ko_2026_icet} and \url{https://github.com/josephko91/ICE-T.git}.

The data processing pipeline is written in Python (developed and validated in version 3.13) and depends on numpy, pandas, xarray, PyYAML, pyarrow, and NetCDF. Plotting and QC additionally require matplotlib. Analysis, testing, and mapping scripts use further optional packages (scipy, scikit-learn, umap-learn, shap, pytest, cartopy). The datasets were built and validated against exact pinned versions are recorded in a \texttt{requirements.txt} file in the code repository. Output is only guaranteed reproducible against those versions; older releases are untested.

Campaign-specific processing parameters, including each campaign's raw file locations and the priority order used to select among multiple water vapor instruments where more than one was flown, are set in a single version-controlled configuration file rather than hard-coded in the parsing code, so that these choices can be audited and changed by a user who wants to regenerate the dataset under different assumptions.

\section{References}




\bibliographystyle{unsrt} 
\bibliography{references.bib} 

\section{Funding}
We acknowledge funding from NSF through the Learning the Earth with Artificial Intelligence and Physics (LEAP) Science and Technology Center (STC) (Award \#2019625). This research was also financially supported in part by the Wallenberg AI, Autonomous Systems and Software Program (WASP), and the Excellence Center at Linköping--Lund in Information Technology (ELLIIT). 

\section{Acknowledgments}
The collaboration was initiated during the ELLIIT Focus Period on Machine Learning for Climate Science in Linköping, 2024, and we thank ELLIIT for the support during the program. Computations were enabled by the Berzelius resource at the National Supercomputer Centre, provided by the Knut and Alice Wallenberg Foundation.

\end{document}